\documentclass[reprint,superscriptaddress,amsmath,amssymb,aps,prb,floatfix,longbibliography]{revtex4-2}
\usepackage{upgreek}
\usepackage[T1]{fontenc}
\usepackage{graphicx}
\usepackage{xcolor}
\usepackage{bm}
\usepackage{hyperref}
\usepackage[version=4]{mhchem}
\hypersetup{colorlinks=true,linkcolor=blue,citecolor=blue,urlcolor=blue,
pdftitle={Large upper critical field beyond the Pauli limit in K1+deltaMo6Se8}}

\begin{document}
\title{Large upper critical field beyond the Pauli limit in the Chevrel-phase superconductor K$_{1+\delta}$Mo$_6$Se$_8$}

\author{Ningxi Yang}
\thanks{These authors contributed equally to this work. }
\affiliation{Low Temperature Physics Laboratory, School of Physics \& Center of Quantum Materials and Devices, Chongqing University, Chongqing 401331, China}

\author{Yunqing Shi}
\thanks{These authors contributed equally to this work. }
\affiliation{Institute of Physics and Beijing National Laboratory for Condensed Matter Physics, Chinese Academy of Sciences, Beijing 100190, China}
\affiliation{School of Physical Sciences, University of Chinese Academy of Sciences, Beijing 100049, China}

\author{Ying Zhu}
\thanks{These authors contributed equally to this work. }
\affiliation{Low Temperature Physics Laboratory, School of Physics \& Center of Quantum Materials and Devices, Chongqing University, Chongqing 401331, China}

\author{Yuan Tang}
\affiliation{Low Temperature Physics Laboratory, School of Physics \& Center of Quantum Materials and Devices, Chongqing University, Chongqing 401331, China}

\author{Hongye Zhang}
\affiliation{Low Temperature Physics Laboratory, School of Physics \& Center of Quantum
Materials and Devices, Chongqing University, Chongqing 401331, China}

\author{Jingyang Zhu}
\affiliation{Low Temperature Physics Laboratory, School of Physics \& Center of Quantum Materials and Devices, Chongqing University, Chongqing 401331, China}

\author{Xiong Wang}
\affiliation{Low Temperature Physics Laboratory, School of Physics \& Center of Quantum Materials and Devices, Chongqing University, Chongqing 401331, China}

\author{Aifeng Wang}
\affiliation{Low Temperature Physics Laboratory, School of Physics \& Center of Quantum
Materials and Devices, Chongqing University, Chongqing 401331, China}

\author{Yisheng Chai}
\affiliation{Low Temperature Physics Laboratory, School of Physics \& Center of Quantum
Materials and Devices, Chongqing University, Chongqing 401331, China}

\author{Xiaoyuan Zhou}
\affiliation{Low Temperature Physics Laboratory, School of Physics \& Center of Quantum
Materials and Devices, Chongqing University, Chongqing 401331, China}

\author{Frederic Hardy}
\affiliation{Institute for Quantum Materials and Technologies, Karlsruhe Institute of Technology, Kaiserstraße 12, 76131 Karlsruhe, Germany}

\author{Binbin Ruan}
\email{bbruan@cqu.edu.cn}
\affiliation{Low Temperature Physics Laboratory, School of Physics \& Center of Quantum Materials and Devices, Chongqing University, Chongqing 401331, China}

\author{Zhian Ren}
\email{renzhian@iphy.ac.cn}
\affiliation{Institute of Physics and Beijing National Laboratory for Condensed Matter Physics, Chinese Academy of Sciences, Beijing 100190, China}
\affiliation{School of Physical Sciences, University of Chinese Academy of Sciences, Beijing 100049, China}
 
\author{Mingquan He}
\email{mingquan.he@cqu.edu.cn}
\affiliation{Low Temperature Physics Laboratory, School of Physics \& Center of Quantum
Materials and Devices, Chongqing University, Chongqing 401331, China}
\date{\today}

\begin{abstract}
We investigate the superconducting properties of the recently discovered Chevrel-phase superconductor K$_{1+\delta}$Mo$_6$Se$_8$ ($\delta \simeq 0.37$) through electrical transport, magnetization, specific heat, and point-contact spectroscopy measurements, combined with first-principles electronic structure calculations. The resistive superconducting transition begins at $T_{\mathrm c}^{\mathrm{onset}}=8.9$ K, with zero resistance reached at $T_{\mathrm c}^{\mathrm{zero}}=8.4$ K. Bulk superconductivity is confirmed by nearly complete diamagnetic shielding and a pronounced specific-heat anomaly. The electronic specific heat and point-contact spectra are predominantly consistent with a superconducting gap of approximately 1.5--1.7 meV, while deviations from a single-gap description suggest the possible presence of a smaller secondary gap. Remarkably, the upper critical field reaches $\mu_0H_{\mathrm{c2}}(0)\approx26.7$ T, substantially exceeding the weak-coupling Pauli limiting field of approximately 16.6 T. This unusually high upper critical field is likely dominated by orbital pair breaking, with a short mean free path, low Fermi velocity, and possible multiband effects enhancing the orbital limiting field, while spin-orbit interactions may suppress paramagnetic pair breaking. These findings suggest that K$_{1+\delta}$Mo$_6$Se$_8$ is a promising platform for exploring the interplay between multiband electronic structure, spin-orbit effects, and high-field superconductivity in selenium-based Chevrel phases.

\end{abstract}

\maketitle

\section{Introduction}
\begin{figure*}[t]
\centering
\includegraphics[width=0.86\textwidth]{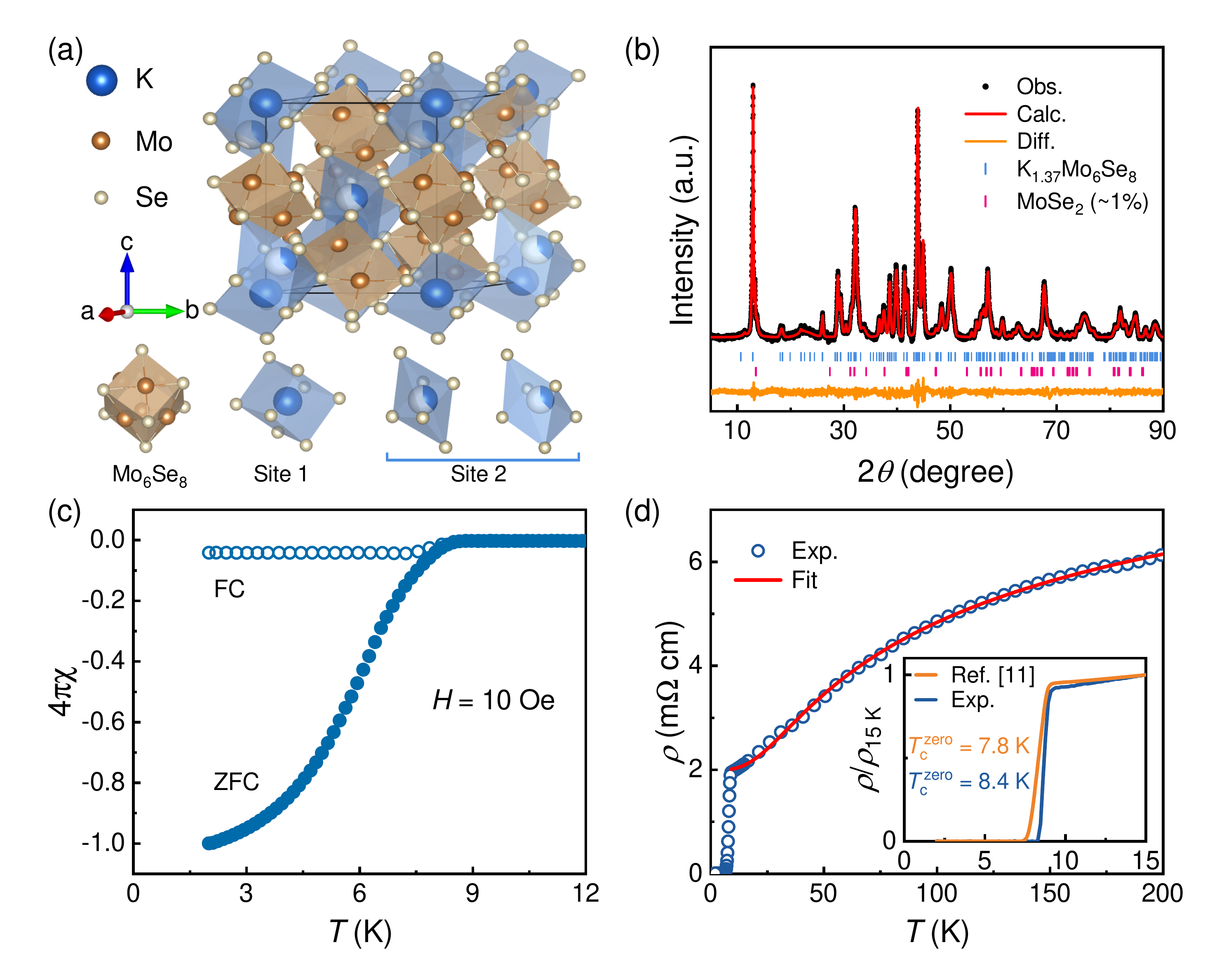}
\caption{Magnetization and electrical resistivity of K$_{1+\delta}$Mo$_6$Se$_8$. (a) Crystal structure, showing complete K occupation of site 1 and partial occupation of site 2. (b) Powder XRD pattern. (c) Magnetic susceptibility measured under zero-field-cooled (ZFC) and field-cooled (FC) conditions in an applied field of 10 Oe. (e) Temperature dependence of the zero-field resistivity. The red solid line is a fit to the parallel-resistor model in Eq.~(\ref{eq:parallel}). The inset compares the low-temperature resistivity of the present sample (Exp.) with that reported in our previous study (Ref.) \cite{Shi2025K}. The present sample has a higher zero-resistance temperature, $T_{\mathrm c}^{\mathrm{zero}}=8.4$ K.}
\label{fig1}
\end{figure*}

Exploring superconductors with large upper critical fields is of both fundamental and practical importance. Of particular interest are Chevrel-phase superconductors, which exhibit moderate superconducting transition temperatures $T_\mathrm{c}<15$ K but unusually high upper critical fields reaching approximately 60 T \cite{Matthias1972,Fischer_1974,Fischer1978,PENA201595,Hampshire2022}. Chevrel phases, discovered by Chevrel \textit{et al.} in the 1970s~\cite{Chevrel1971}, form a family of cluster-based compounds with the general composition $A_y$Mo$_6X_8$. Their structural motif consists of a Mo$_6$ octahedron surrounded by eight chalcogen atoms ($X=\mathrm{S,~Se,~Te}$), with metal atoms $A$ occupying interstitial positions between Mo$_6X_8$ units [Fig.~\ref{fig1}(a)]. More than 25 metal species can occupy these interstitial sites at varying concentrations ($0\leq y\leq4$), giving rise to more than 100 compounds, nearly half of which are superconductors \cite{Fischer1978,PENA201595,Hampshire2022}. On the Uemura plot, Chevrel-phase superconductors lie close to several unconventional superconductors, including high-$T_\mathrm{c}$ cuprates and heavy-fermion systems \cite{Uemura1991,Uemura_2004}. Moreover, many Chevrel-phase superconductors exhibit exceptionally large upper critical fields. For example, Gd$_{0.2}$\ce{PbMo6S8} has $T_\mathrm{c}\sim14.3$ K and $\mu_0H_\mathrm{c2}(0)\sim60$ T \cite{Fischer1978}. 

Although high-field superconductivity is common among sulfide Chevrel phases, their selenide and telluride counterparts generally exhibit lower upper critical fields \cite{Fischer_1974,Fischer1978,PENA201595,Hampshire2022}. Nevertheless, pristine \ce{Mo6Se8} has a relatively large upper critical field of $\mu_0H_\mathrm{c2}(0)\sim11$ T despite its modest $T_\mathrm{c}\sim6.3$ K \cite{Fischer1978}. La intercalation increases these values to $\mu_0H_\mathrm{c2}(0)\sim44.5$ T and $T_\mathrm{c}\sim10.8$ K \cite{Fischer1978,FONER1976}. These observations highlight selenide Chevrel phases as a promising yet relatively unexplored platform for investigating high-field superconductivity. Recently, we reported bulk superconductivity in \ce{NaMo6Se8}, with $T_{\mathrm c}^{\mathrm{onset}}=9.7$ K and an upper critical field of approximately 33 T \cite{Shi2026Na}. We also successfully synthesized a previously unreported, metastable K-intercalated phase, K$_{1+\delta}$\ce{Mo6Se8} \cite{Shi2025K}. Similar to its Na counterpart, K$_{1+\delta}$\ce{Mo6Se8} exhibits a moderate transition temperature of $T_{\mathrm c}^{\mathrm{onset}}=8.9$ K but a high upper critical field of approximately 26 T \cite{Shi2025K}. Despite extensive studies of Chevrel-phase superconductors, the microscopic mechanisms underlying their exceptionally high upper critical fields remain incompletely understood. 

Here we combine transport and thermodynamic measurements with point-contact spectroscopy (PCS) and electronic structure calculations to investigate polycrystalline K$_{1+\delta}$Mo$_6$Se$_8$ ($\delta\simeq0.37$). The samples exhibit a sharp resistive transition between $T_{\mathrm c}^{\mathrm{onset}}=8.9$ K and $T_{\mathrm c}^{\mathrm{zero}}=8.4$ K. Both bulk specific-heat and local PCS measurements reveal a dominant superconducting energy scale of approximately 1.5--1.7 meV. A two-band fitting of the temperature dependence of the upper critical field yields a large upper critical field at zero temperature $\mu_0H_\mathrm{c2}=26.7$ T. We discuss these observations in terms of spin-orbit interactions, a short mean free path, low Fermi velocities, and possible multiband superconductivity.

\section{Experimental and Computational Methods}

Polycrystalline K$_{1+\delta}$Mo$_6$Se$_8$ samples were synthesized using the solid-state method reported in Ref.~\onlinecite{Shi2025K}. A Mo$_6$Se$_8$ precursor was prepared from Mo powder (99.9\%) and Se (99.999\%) by heating at 1200 $^{\circ}$C for 20 h followed by quenching. The precursor was mixed with K (99.5\%) in a nominal ratio corresponding to K$_{1.4}$Mo$_6$Se$_8$, placed in an alumina crucible, and sealed in a Ta tube under 0.05 MPa of Ar. After heating at 420 $^{\circ}$C for 20 h, the product was thoroughly ground, cold-pressed into pellets, sealed again in a Ta tube, and annealed at 500 $^{\circ}$C for 48 h. This low-temperature route accommodates the metastability of the K-intercalated phase. The composition is denoted K$_{1+\delta}$Mo$_6$Se$_8$ with $\delta\simeq0.37$ determined by structural and compositional characterization \cite{Shi2025K}.

Room-temperature powder X-ray diffraction (XRD) measurements were performed using a Rigaku MiniFlex diffractometer with Cu $K_{\alpha}$ radiation. Before physical-property measurements, the powder samples were cold-pressed and annealed at 420 $^{\circ}$C under 2 GPa for 1 h. Electrical resistivity was measured on a compacted pellet using a standard four-probe method in a Physical Property Measurement System (PPMS, Quantum Design DynaCool, 14 T). Heat capacity was measured using the relaxation method in the PPMS. Magnetization measurements were performed using a Magnetic Property Measurement System (MPMS3, Quantum Design).

PCS measurements were performed using a soft point- contact method \cite{Daghero_point,ando_point}. A small drop of silver paste connected to a thin Pt wire (30 $\upmu$m in diameter) was applied to the sample surface. Point contacts were formed between individual silver grains in the paste and the sample surface. Differential resistance, $dV/dI$, was measured using a Keithley 6221 current source and a Keithley 2182A nanovoltmeter in the differential-resistance measurement configuration. Differential conductance was obtained as $dI/dV=(dV/dI)^{-1}$.

First-principles calculations were performed within density functional theory (DFT) using the Vienna Ab-initio Simulation Package (VASP) \cite{Kresse1993,Kresse1996}. The projector augmented-wave (PAW) method and the Perdew--Burke--Ernzerhof (PBE) exchange--correlation functional were employed \cite{Kresse1999,Perdew1996}. An ordered K$_{1.33}$Mo$_6$Se$_8$ model was used to approximate the experimental K content and partially occupied K sublattice. Several K-site configurations were compared and found to have similar total energies. An inversion-symmetric configuration was selected for subsequent calculations. The plane-wave energy cutoff and electronic convergence threshold were set to 520~eV and $10^{-6}$~eV, respectively. Self-consistent calculations used a $\Gamma$-centered $9\times9\times9$ $k$-point mesh for both Mo$_6$Se$_8$ and K$_{1.33}$Mo$_6$Se$_8$. Electronic band structures and densities of states (DOS) were calculated for both compounds, with a $12\times12\times12$ $k$-point mesh used for the DOS. The Fermi surfaces of K$_{1.33}$Mo$_6$Se$_8$ were calculated using a $14\times14\times10$ $k$-point mesh and visualized using IFermi \cite{Ganose2021}. All calculations assumed a nonmagnetic state and were performed both with and without spin-orbit coupling (SOC).

\section{Results}

\begin{figure*}[t]
\centering
\includegraphics[width=\textwidth]{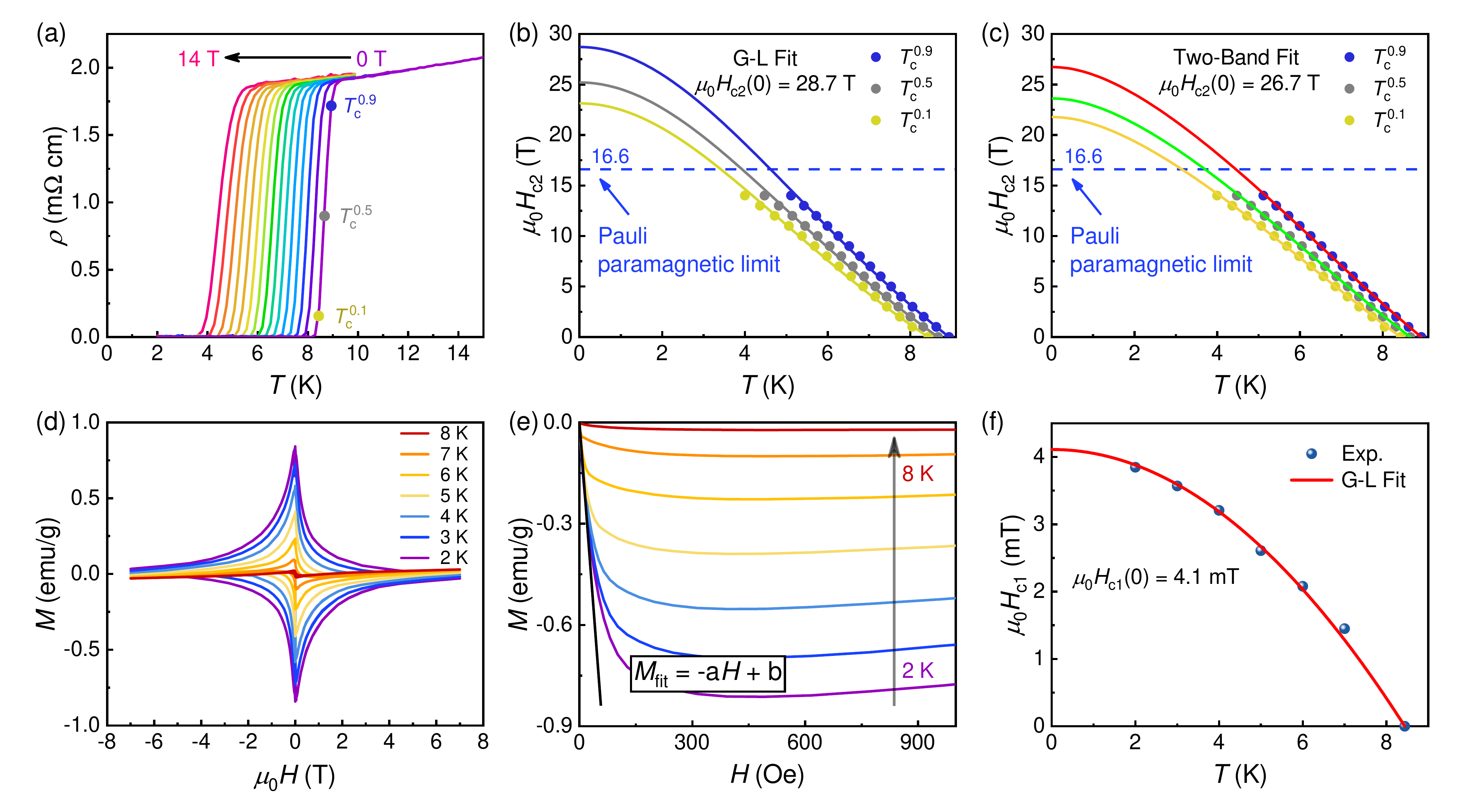}
\caption{Critical fields of K$_{1+\delta}$Mo$_6$Se$_8$. (a) Low-temperature resistivity measured in selected magnetic fields. The transition temperatures $T_\mathrm{c}^{0.9}$, $T_\mathrm{c}^{0.5}$, and $T_\mathrm{c}^{0.1}$ are defined by the resistivity reaching 90\%, 50\%, and 10\% of its normal-state value $\rho(10~\mathrm{K})$, respectively. (b),(c) Temperature dependence of the upper critical field analyzed using the Ginzburg--Landau interpolation and the two-band model, respectively. Dashed horizontal lines indicate the weak-coupling Pauli field of 16.6 T. (d) Isothermal magnetization measured at selected temperatures. (e) Initial magnetization curves, with the flux-entry field determined from the departure from the linear response $M_\mathrm{fit}=-aH+b$. (f) Temperature dependence of the lower critical field after demagnetization correction. The red solid line is a Ginzburg--Landau fit.}
\label{fig2}
\end{figure*}

The structural motif of K$_{1+\delta}$Mo$_6$Se$_8$ is illustrated in Fig.~\ref{fig1}(a). Interstitial K atoms reside between Mo$_6$Se$_8$ clusters and donate charge to the cluster-derived electronic states. Chevrel phases contain several interstitial cavities and channels that can accommodate guest ions \cite{Levi2009}. Large ions, including Pb, Sn, alkali metals, and lanthanides, generally favor the principal intercluster cavity, whereas smaller ions such as Cu, Fe, Ni, and Co can occupy off-center or other interstitial positions \cite{Fischer1978,PENA201595,Hampshire2022}. Following the site numbering of our previous structural refinement, K$_{1+\delta}$Mo$_6$Se$_8$ has nearly complete occupation of the principal cavity (site 1) and partial occupation of a channel site (site 2), giving $\delta\simeq0.37$~\cite{Shi2025K}. K intercalation lowers the symmetry from trigonal $R\bar{3}$ in \ce{Mo6Se8} to triclinic $P\bar{1}$. This differs from NaMo$_6$Se$_8$, which retains $R\bar{3}$ symmetry with Na occupying only site 1~\cite{Shi2026Na}. Figure~\ref{fig1}(b) shows the powder XRD pattern of the present sample. The refinement is consistent with our previous study, yielding $\delta\simeq0.37$ and lattice parameters $a=9.6355$, $b=9.6153$, and $c=12.1653$ \AA. Additional diffraction peaks attributable to \ce{MoSe2} indicate an impurity fraction of approximately 1\%, slightly lower than the $\sim2.3$\% reported in our previous study \cite{Shi2025K}. These impurities are absent from the \ce{Mo6Se8} precursor and are likely produced during K intercalation \cite{Shi2025K}.

Figure~\ref{fig1}(c) shows the low-temperature dc magnetic susceptibility of K$_{1+\delta}$Mo$_6$Se$_8$, with a clear diamagnetic response below approximately 9 K. The zero-field-cooled (ZFC) signal approaches $4\pi\chi\simeq-1$ at approximately 2 K, indicating a large superconducting shielding fraction. The field-cooled (FC) response is considerably smaller, implying substantial flux pinning. Compared with the previously studied sample \cite{Shi2025K}, whose ZFC response reached $4\pi\chi\simeq-0.67$, the present sample exhibits stronger diamagnetic shielding. Improved sample quality is also suggested by the electrical resistivity in Fig.~\ref{fig1}(d). The zero-field resistivity decreases on cooling throughout the measured normal-state temperature range, indicating metallic behavior. In contrast, the previous sample exhibited a semiconducting-like temperature dependence above approximately 150 K and metallic behavior below this temperature \cite{Shi2025K}. As shown in the inset of Fig.~\ref{fig1}(d), the present sample reaches zero resistance at $T_\mathrm{c}^{\mathrm{zero}}=8.4$ K, compared with 7.5 K in the earlier sample \cite{Shi2025K}. Both samples have the same onset temperature, $T_\mathrm{c}^{\mathrm{onset}}=8.9$ K, defined by the resistivity reaching 90\% of its normal-state value. These sample-dependent magnetic and transport responses may reflect differences in impurity content and intergrain connectivity. In particular, semiconducting \ce{MoSe2} impurities may contribute to the resistivity differences \cite{HU_MoSe2}. Further improvements in sample quality may narrow the resistive transition and increase $T_\mathrm{c}^{\mathrm{zero}}$ toward the onset temperature.

The normal-state resistivity increases monotonically with temperature, while its slope decreases at higher temperatures. This behavior can be described by the empirical parallel-resistor model~\cite{Wiesmann1977,Ioffe-Regel1981},
\begin{equation}
\rho(T)=\left[1/\rho_{\mathrm{sat}}+1/\rho_{\mathrm{BG}}(T)\right]^{-1},
\label{eq:parallel}
\end{equation}
where $\rho_{\mathrm{sat}}$ is a saturation resistivity and the temperature-dependent term is described by a generalized Bloch--Gr\"uneisen expression with exponent $n=3$~\cite{PhysRevB.110.014512,Mayoh2017}:
\begin{equation}
\rho_{\mathrm{BG}}(T)=\rho_{\mathrm{BG}}^0+A\left(\frac{T}{\Theta^{\mathrm R}_\mathrm{D}}\right)^3
\int_0^{\Theta^{\mathrm R}_\mathrm{D}/T}\frac{x^3\,dx}{(e^x-1)(1-e^{-x})}.
\label{eq:bg}
\end{equation}
Here $\rho_{\mathrm{BG}}^0$ is the residual resistivity of the Bloch--Gr\"uneisen channel, $A$ is a constant describing the electorn-phonon scattering strength, and $\Theta^{\mathrm R}_\mathrm{D}$ is a characteristic transport Debye temperature. The fit gives $\Theta^{\mathrm R}_\mathrm{D}=155.7$ K, $\rho_{\mathrm{sat}}=8.93$ m$\Omega$ cm, and $\rho^0_{\mathrm{BG}}=2.56$ m$\Omega$ cm. For comparison, the corresponding fit for NaMo$_6$Se$_8$ gives $\Theta^{\mathrm R}_\mathrm{D}=295.1$ K, $\rho_{\mathrm{sat}}=2.41$ m$\Omega$ cm, and $\rho^0_\mathrm{BG}=0.580$ m$\Omega$ cm~\cite{Shi2026Na}. The K compound thus has a lower transport phonon energy scale and larger saturation and residual resistivities. These differences are compatible with changes in lattice dynamics and stronger electronic scattering in K compound, although the absolute resistivity of a polycrystalline pellet also depends on grain connectivity, porosity, and impurities.

Figure~\ref{fig2} summarizes the superconducting properties measured in magnetic fields. Applying a field progressively shifts the resistive transition to lower temperature [Fig.~\ref{fig2}(a)]. Notably, zero resistance persists below approximately 3.5 K in 14 T, indicating a large upper critical field. To estimate $H_{\mathrm{c2}}$, we track the field dependence of $T_\mathrm{c}^{0.9}$, $T_\mathrm{c}^{0.5}$, and $T_\mathrm{c}^{0.1}$, defined by the resistivity reaching 90\%, 50\%, and 10\% of the normal-state value $\rho(10~\mathrm{K})$, respectively. The resulting phase boundaries are shown in Figs.~\ref{fig2}(b) and \ref{fig2}(c). In Fig.~\ref{fig2}(b), they are described using the Ginzburg--Landau (GL) interpolation,
\begin{equation}
\mu_0H_{\mathrm{c2}}(T)=\mu_0H_{\mathrm{c2}}(0)\frac{1-t^2}{1+t^2},
\label{eq:gl}
\end{equation}
where $t=T/T_{\mathrm c}$ is defined separately for each transition criterion. Extrapolation to zero temperature gives $\mu_0H_{\mathrm{c2}}(0)=28.3$, 25.2, and 23.1 T for the 90\%, 50\%, and 10\% criteria, respectively. All three values substantially exceed the weak-coupling Pauli field $\mu_0H_{\mathrm p}=1.86T_{\mathrm c}=16.6$ T \cite{Clogston1962,Chandrasekhar1962}, even when the highest onset temperature, $T_\mathrm{c}=8.9$ K, is used.

We note that near zero field, the $\mu_0H_{\mathrm{c2}}(T)$ curves exhibit slight upward curvature. Similar behavior has been observed in multiband superconductors, including \ce{MgB2}, BaFe$_{1.9}$Ni$_{0.1}$As$_2$, \ce{NbSe2}, and \ce{YRe2SiC} \cite{MgB2,BaFeNiAs,NbSe2,SnNbSe2,YReSiC}. To examine a multiband description, we fit the data in Fig.~\ref{fig2}(c) using the dirty two-band model with orbital pair breaking and negligible interband impurity scattering~\cite{Gurevich2003}:
\begin{align}
&a_0[\ln t+U(h)][\ln t+U(\eta h)]\nonumber\\
&\quad+a_1[\ln t+U(h)]+a_2[\ln t+U(\eta h)]=0.
\label{eq:twoband}
\end{align}
Here $U(x)=\psi(1/2+x)-\psi(1/2)$, where $\psi$ is the digamma function, $\eta=D_2/D_1$ is the ratio of the band diffusivities, and $h=\hbar D_1\mu_0H_{\mathrm{c2}}/(2\Phi_0 k_{\mathrm B}T)$, with $\Phi_0$ the flux quantum. The coupling coefficients are $a_0=2w/\lambda_0$, $a_1=1+\lambda_-/\lambda_0$, and $a_2=1-\lambda_-/\lambda_0$, where $w=\lambda_{11}\lambda_{22}-\lambda_{12}\lambda_{21}$, $\lambda_-=\lambda_{11}-\lambda_{22}$, and $\lambda_0=(\lambda_-^2+4\lambda_{12}\lambda_{21})^{1/2}$. The $\lambda_{ij}$ describe intra- and interband pairing interactions. This model describes the measured curves well and yields $\mu_0H_{\mathrm{c2}}(0)=26.7$, 23.6, and 21.8 T for the 90\%, 50\%, and 10\% criteria, respectively. Although the extrapolated field depends on both the model and the transition criterion, all estimated values exceed the weak-coupling Pauli limiting field. For the following analysis, we adopt $\mu_0H_{\mathrm{c2}}(0)=26.7$ T from the two-band fit to the 90\% criterion, which also gives $\eta=D_2/D_1=3.68$. 

Figure~\ref{fig2}(d) shows the isothermal magnetization $M(H)$ of K$_{1+\delta}$\ce{Mo6Se8}, with hysteresis characteristic of a type-II superconductor. The initial magnetization curves in Fig.~\ref{fig2}(e) are used to estimate the lower critical field $H_{\mathrm{c1}}$. Assuming that the low-field response at 2 K corresponds to complete Meissner screening, we fit its linear region to $M_\mathrm{fit}=-aH+b$, where $b$ is a constant. For mass magnetization in cgs units, $a=[4\pi\rho_\mathrm{m}(1-N)]^{-1}$, where $\rho_\mathrm{m}$ is the sample mass density in g\,cm$^{-3}$, and this analysis gives a demagnetization factor of $N=0.19$. The departure from the linear response defines an apparent flux-entry field, which is corrected by the factor $1/(1-N)$ to estimate $H_{\mathrm{c1}}$. Figure~\ref{fig2}(f) presents the temperature dependence of $H_{\mathrm{c1}}$, which can be well described by the GL model $\mu_0H_{\mathrm{c1}}(T)=\mu_0H_{\mathrm{c1}}(0)[1-(T/T_\mathrm{c})^2]$, yielding $\mu_0H_{\mathrm{c1}}(0)=4.1$ mT.

Using the estimated $\mu_0H_{\mathrm{c2}}(0)$ and $\mu_0H_{\mathrm{c1}}(0)$, we obtain the effective zero-temperature GL coherence length $\xi_{\mathrm{GL}}(0)$ and magnetic penetration depth $\lambda_\mathrm{GL}(0)$ from
\begin{equation}
\xi_{\mathrm{GL}}(0)=\left[\frac{\Phi_0}{2\pi\mu_0H_{\mathrm{c2}}(0)}\right]^{1/2},
\label{eq:xi}
\end{equation}
\begin{equation}
\mu_0H_{\mathrm{c1}}(0)=\frac{\Phi_0}{4\pi\lambda^2_\mathrm{GL}(0)}(\ln\kappa+0.497),
\end{equation}
where $\kappa=\lambda_\mathrm{GL}/\xi_{\mathrm{GL}}$ is the GL parameter. The resulting values are $\xi_{\mathrm{GL}}(0)=3.5$ nm, $\lambda_\mathrm{GL}(0)=464.2$ nm, and $\kappa=132.2$. The large value $\kappa\gg1/\sqrt{2}$ places K$_{1+\delta}$Mo$_6$Se$_8$ well within the type-II regime. Similarly large GL parameters have been reported for \ce{NaMo6Se8} \cite{Shi2026Na} and \ce{SnMo6S8} \cite{SnMo6S8}.

\begin{figure*}[t]
\centering
\includegraphics[width=0.87\textwidth]{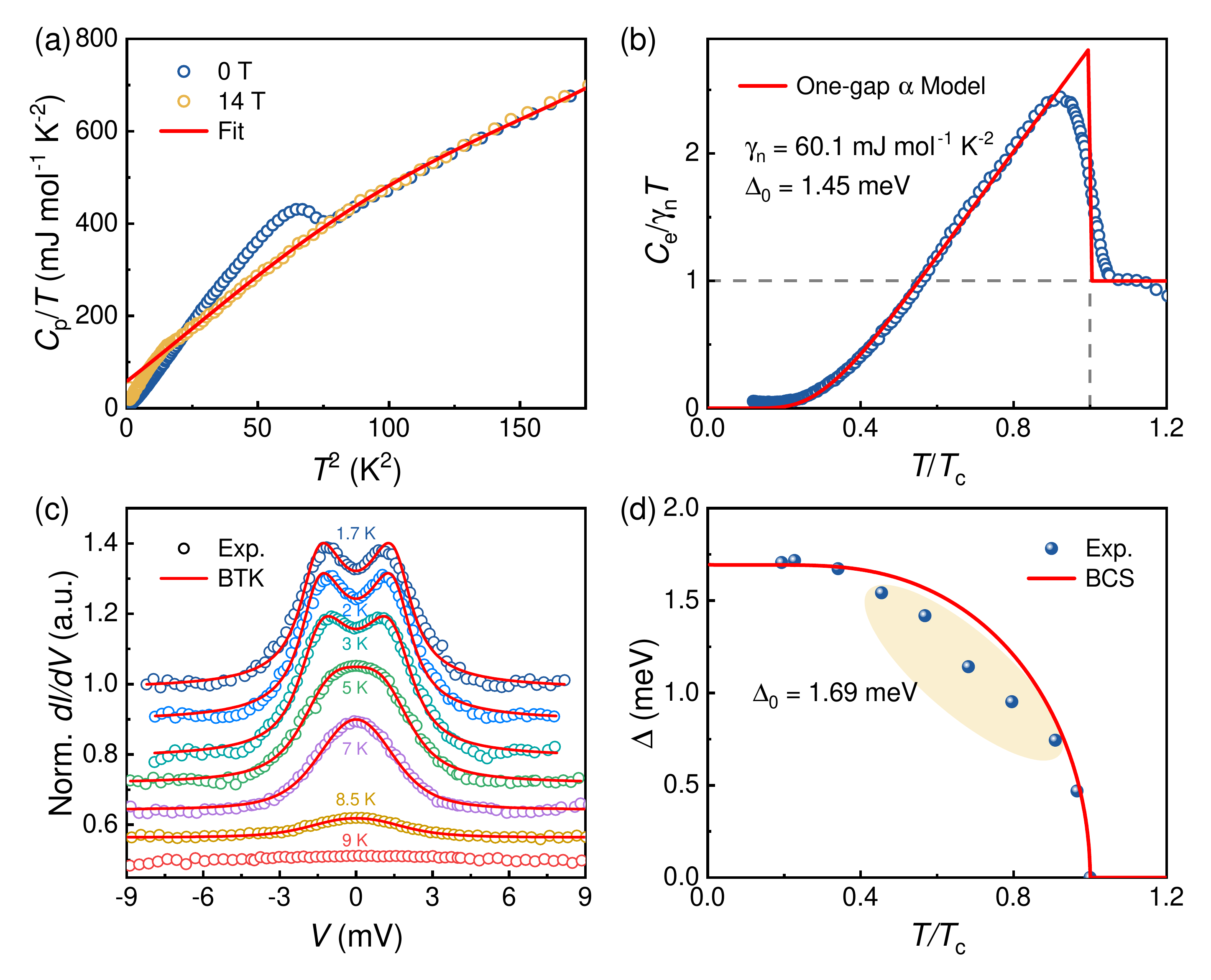}
\caption{Specific heat and point-contact spectroscopy of K$_{1+\delta}$Mo$_6$Se$_8$. (a) Specific heat plotted as $C_p/T$ versus $T^2$ at 0 and 14 T. The solid curve is the polynomial normal-state background. (b) Zero-field electronic specific heat after subtraction of the lattice contribution, normalized by $\gamma_{\mathrm n}T$, with $\gamma_{\mathrm n}=60.1$ mJ mol$^{-1}$ K$^{-2}$. The solid curve is a single-gap $\alpha$-model fit with $\Delta_0=1.45$ meV. (c) Normalized point-contact differential-conductance spectra at selected temperatures, offset vertically for clarity. Red curves are single-gap BTK fits. (d) Temperature dependence of the superconducting gap extracted from the BTK analysis in (c). The red curve shows a BCS gap temperature dependence with $\Delta_0=1.69$ meV.}
\label{fig3}
\end{figure*}

Figure~\ref{fig3}(a) displays the low-temperature specific heat of K$_{1+\delta}$Mo$_6$Se$_8$, measured down to 0.5 K. A clear zero-field anomaly near 8--9 K provides thermodynamic evidence for a bulk superconducting transition. The anomaly remains visible near 3 K in 14 T, consistent with the low-temperature resistive transition and the large upper critical field. To isolate the electronic specific heat, we estimate the normal-state background by a least-squares fit to the 14 T data between 5 and 13 K:
\begin{equation}
C_{\mathrm n}(T)=\gamma_{\mathrm n}T+\beta_3T^3+\beta_5T^5+\beta_7T^7.
\label{eq:cp}
\end{equation}
The normal-state electronic contribution is $C_e(T)=\gamma_{\mathrm n}T$, while the field-independent lattice contribution is modeled as $C_\mathrm{lat}(T)=\beta_3T^3+\beta_5T^5+\beta_7T^7$. Here $\gamma_\mathrm{n}$ is the Sommerfeld coefficient. The leading lattice coefficient is related to an effective Debye temperature by $\beta_3=12\pi^4NR/(5\Theta_\mathrm{D}^3)$, where $N=15.37$ is the number of atoms per formula unit and $R$ is the molar gas constant. The fit [red solid line in Fig.~\ref{fig3}(a)] gives $\gamma_\mathrm{n}=60.1~\mathrm{mJ\,mol^{-1}\,K^{-2}}$ and $\Theta_\mathrm{D}=189.2$ K. This temperature is comparable to the Debye temperature 155.7 K estimated from the resistivity data, although the two temperatures weight different parts of the phonon spectrum.

The zero-field electronic specific heat, $C_e(T)=C_{\mathrm p}(T)-C_\mathrm{lat}(T)$, satisfies entropy balance at $T_\mathrm{c}=8.4$ K and is plotted as $C_e/(\gamma_\mathrm{n}T)$ versus $T/T_\mathrm{c}$ in Fig.~\ref{fig3}(b). Most of its temperature dependence is captured by a single-gap $\alpha$ model [red solid line in Fig.~\ref{fig3}(b)]. This phenomenological model uses the normalized BCS gap temperature dependence while allowing $\alpha=\Delta_0/(k_{\mathrm B}T_{\mathrm c})$ to vary~\cite{Padamsee1973,Johnston2013}. The fit yields $\Delta_0=1.45$ meV and $\alpha\simeq2.0$, modestly above the weak-coupling BCS value of 1.764. Deviations from the single-gap description are visible below $T/T_\mathrm{c}\simeq0.2$. An additional small gap is one possible explanation \cite{Shi2025K,Shi2026Na} and two-gap behavior has also been reported in \ce{PbMo6S8} and \ce{SnMo6S8} \cite{Petrovic2011}. However, the smaller gap contributes only a few percent of the electronic specific heat \cite{Shi2025K,Shi2026Na,Feig2017}. Alternatively, the nearly temperature-independent $C_e/(\gamma_\mathrm{n}T)$ below $T/T_\mathrm{c}\simeq0.2$ may reflect a residual nonsuperconducting electronic contribution or uncertainty in the lattice subtraction.  Because 14 T does not fully suppress superconductivity at the lowest temperatures, the extrapolated lattice background also carries uncertainty. We therefore do not assign the low-temperature excess in $C_e$ uniquely to a second superconducting gap.

To further investigate the superconducting gap, we examine the point-contact spectra in Fig.~\ref{fig3}(c). The spectra are normalized to the normal-state conductance at large bias ($|V|>5$ mV) and offset vertically for clarity. Below 3 K, the differential conductance exhibits a pair of approximately symmetric maxima about zero bias, characteristic of Andreev reflection at a normal-metal--superconductor (N/S) interface with finite transparency. These features broaden and weaken on warming and disappear at 9 K. Within the Blonder--Tinkham--Klapwijk (BTK) framework, the normalized differential conductance $G(V,T)=(dI/dV)_S/(dI/dV)_N$ is given by~\cite{BTK1982}
\begin{equation}
G(V,T)=\int_{-\infty}^{+\infty}\frac{\partial f_0(E-eV,T)}{\partial(eV)}\frac{\sigma_s(E)}{\sigma_N}\,dE,
\label{btk}
\end{equation}

\begin{equation}
\sigma_N = \frac{1}{1+Z^2},
\end{equation}

\begin{equation}
\sigma_s(E)
= \sigma_N
\frac{
1+\sigma_N|\gamma(E)|^2
+(\sigma_N-1)|\gamma(E)^2|^2
}{
\left|1+(\sigma_N-1)\gamma(E)^2\right|^2
},
\end{equation}

\begin{equation}
\gamma(E) =
\frac{(E+i\Gamma)-\sqrt{(E+i\Gamma)^2-\Delta^2}}
{\Delta},
\end{equation}
where $f_0(E,T)$ is the Fermi distribution function, $Z$ is the dimensionless interface barrier strength, $\Delta$ is the superconducting gap, and $\Gamma$ is related to the lifetime $\tau$ of the quasiparticles decay into BCS condensate.

At zero temperature, an ideal transparent interface ($Z=0$, $\Gamma=0$) has twice the normal-state conductance for $|eV|<\Delta$ because of Andreev reflection. A finite barrier reduces this subgap enhancement and produces maxima near the gap edges, as observed below 3 K [Fig.~\ref{fig3}(c)], while a finite $\Gamma$ broadens the spectral features. The spectra measured below 9 K are well described by the BTK model (red curves), using temperature-independent $Z=0.35$ and $\Gamma=0.38$ meV while allowing $\Delta$ to vary with temperature. The extracted $\Delta(T)$ [Fig.~\ref{fig3}(d)] broadly follows the BCS temperature dependence and extrapolates to $\Delta_0=1.69$ meV. This is close to the calorimetric value, indicating that both probes are dominated by a gap scale of approximately 1.5--1.7 meV. Small deviations from the BCS temperature dependence occur at intermediate temperatures. Similar deviations have been reported in \ce{PbMo6S8} and \ce{SnMo6S8} \cite{Petrovic2011}, as well as in multiband superconductors such as \ce{MgB2} \cite{Bobba_2003} and LaFeAsO$_{1-x}$F$_x$ \cite{LaFeAs}. Together with the upper-critical-field analysis in Fig.~\ref{fig2}(c), these observations are compatible with multiband superconductivity in K$_{1+\delta}$Mo$_6$Se$_8$. However, no distinct second gap is resolved in our PCS spectra down to 1.7 K. Further spectroscopic measurements, particularly on single crystals, would help establish the detailed gap structure.

\begin{figure*}[t]
\centering
\includegraphics[width=\textwidth]{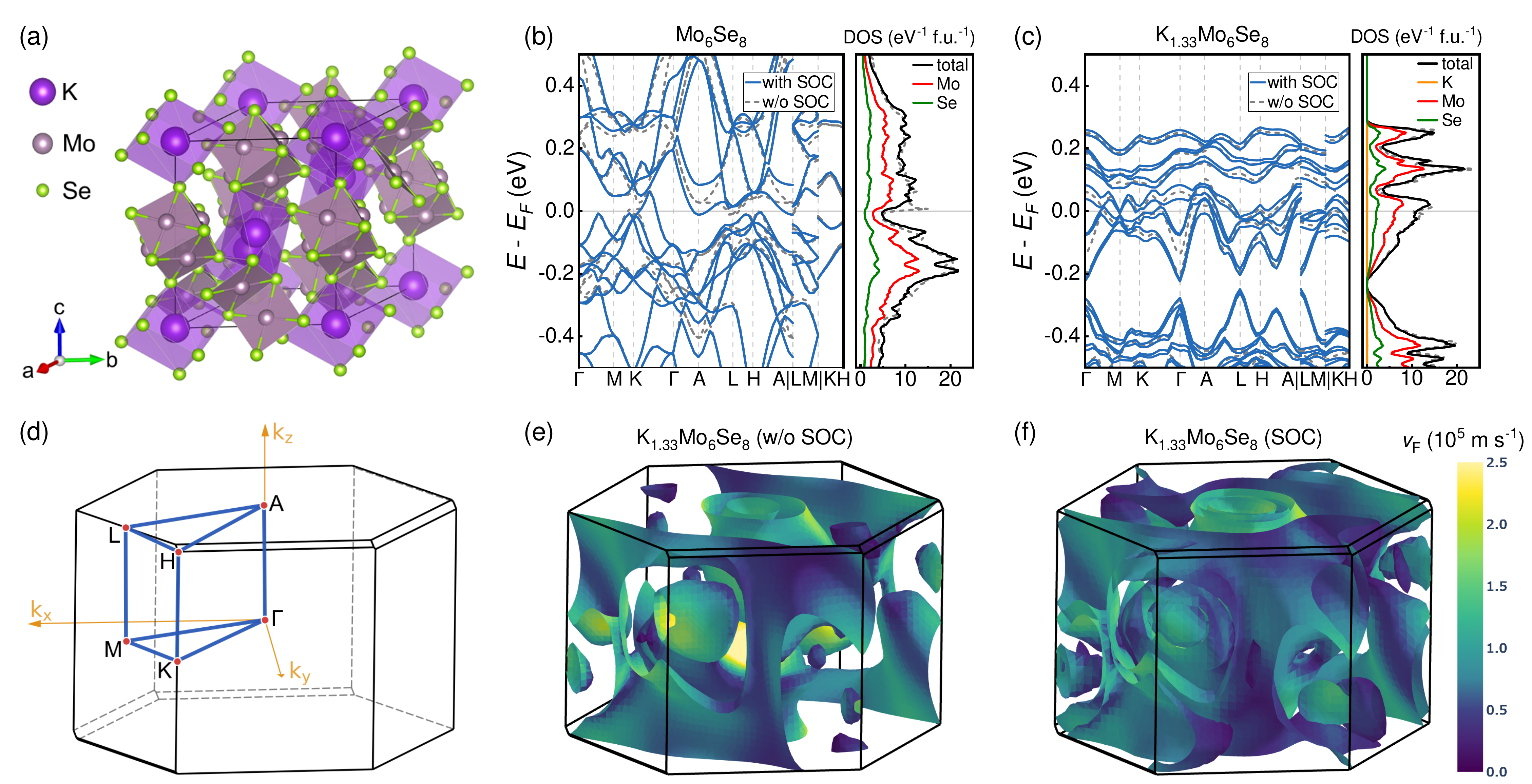}
\caption{Crystal and electronic structures. (a) Ordered K$_{1.33}$Mo$_6$Se$_8$ model used in the DFT calculations. (b),(c) Calculated band structures and element-resolved densities of states for Mo$_6$Se$_8$ and K$_{1.33}$Mo$_6$Se$_8$, respectively. Blue solid and gray dashed bands denote calculations with and without SOC. (d) Brillouin zone and pseudohexagonal $k$-path used to facilitate comparison with the parent compound. (e),(f) Fermi surfaces of K$_{1.33}$Mo$_6$Se$_8$ calculated without and with SOC, respectively. The color bar represents the magnitude of the Fermi velocity in units of $10^5$ m s$^{-1}$.}
\label{fig4}
\end{figure*}

\section{Discussion}

The parent compound \ce{Mo6Se8} is a superconductor with $T_\mathrm{c}=6.3$ K \cite{Fischer1978}. K intercalation raises the onset transition temperature to 8.9 K. An enhanced DOS near the Fermi level has been associated with higher $T_\mathrm{c}$ in Chevrel phases \cite{Fischer1978,Chen2018}, suggesting that a similar effect may contribute in K$_{1+\delta}$Mo$_6$Se$_8$. To examine this possibility, Fig.~\ref{fig4} compares the calculated electronic structures of Mo$_6$Se$_8$ and K$_{1.33}$Mo$_6$Se$_8$, with $\delta=0.33$ approximating the experimental composition. For comparison with the parent compound, the K$_{1.33}$Mo$_6$Se$_8$ bands are plotted along the pseudohexagonal path in Fig.~\ref{fig4}(d), rather than a high-symmetry path of its own Brillouin zone. Several bands cross the Fermi level in both compounds, establishing their multiband electronic character [Figs.~\ref{fig4}(b) and \ref{fig4}(c)]. The DOS near $E_{\mathrm F}$ is dominated by Mo $d$ orbitals, with smaller Se contributions. K contributes little directly to the low-energy DOS, but its electron donation shifts $E_{\mathrm F}$ toward a DOS peak. For \ce{Mo6Se8}, the calculated DOS values are $N^\mathrm{cal}(E_{\mathrm F})=7.98$ and 5.21 states eV$^{-1}$ f.u.$^{-1}$ without and with SOC, respectively. In K$_{1.33}$Mo$_6$Se$_8$, they increase to 10.47 and 11.12 states eV$^{-1}$ f.u.$^{-1}$. NaMo$_6$Se$_8$, which has a still higher $T_\mathrm{c}^{\mathrm{onset}}=9.7$ K, has reported theoretical DOS values of 18.3 and 21.7 states eV$^{-1}$ f.u.$^{-1}$ without and with SOC, respectively \cite{Shi2026Na}. This trend suggests that the enhanced DOS associated with alkali-metal electron donation contributes to the higher $T_\mathrm{c}$ of the intercalated compounds.

The measured Sommerfeld coefficient provides a complementary estimate of the quasiparticle DOS, $N^\mathrm{exp}_\gamma(E_{\mathrm F})=3\gamma_{\mathrm n}/(\pi^2k_{\mathrm B}^2N_{\mathrm A})=25.5$ states eV$^{-1}$ f.u.$^{-1}$, including both spin states. Here $\gamma_{\mathrm n}=60.1$ mJ mol$^{-1}$ K$^{-2}$ and $N_{\mathrm A}$ is Avogadro's constant. This thermodynamic DOS includes mass renormalization. If electron--phonon coupling is the dominant source of renormalization, the bare DOS can be approximated as $N^\mathrm{exp}_\mathrm{B}(E_{\mathrm F})=N^\mathrm{exp}_\gamma(E_{\mathrm F})/(1+\lambda_\mathrm{ep})$. The electron--phonon coupling constant $\lambda_\mathrm{ep}$ can be estimated using McMillan's formula \cite{Mcmillan}:
\begin{equation}
\lambda_{\mathrm{ep}} =
\frac{
1.04 + \mu^{*}\ln\left(\frac{\Theta_\mathrm{D}}{1.45T_\mathrm{c}}\right)
}{
\left(1-0.62\mu^{*}\right)
\ln\left(\frac{\Theta_\mathrm{D}}{1.45T_\mathrm{c}}\right)-1.04
}.
\label{eq:McMillan}
\end{equation}
Using the Coulomb pseudopotential $\mu^{*}=0.13$, the calorimetric Debye temperature $\Theta_\mathrm{D}=189.2$ K, and $T_\mathrm{c}=8.4$ K gives $\lambda_\mathrm{ep}\simeq0.94$. This lies within the approximate range of 0.5--1.2 reported for Chevrel-phase superconductors \cite{Fischer1978}. The corresponding bare-DOS estimate is $N^\mathrm{exp}_\mathrm{B}(E_{\mathrm F})\simeq13.13$ states eV$^{-1}$ f.u.$^{-1}$. Experimental bare DOS values for \ce{Mo6Se8} and \ce{NaMo6Se8} are 10.98 and 24.30 states eV$^{-1}$ f.u.$^{-1}$, respectively \cite{Fischer1978,Shi2026Na,Mo6Se8}. The calculations reproduce the bare DOS observed experimentally. For both K$_{1.33}$Mo$_6$Se$_8$ and \ce{NaMo6Se8}, including SOC brings the calculated DOS closer to the experimentally inferred value, indicating its importance to their electronic structures.

The exceptionally high upper critical fields of Chevrel-phase superconductors remain an important open problem. In K$_{1+\delta}$Mo$_6$Se$_8$, the extrapolated upper critical field also exceeds the weak-coupling Pauli limit. Orbital and Pauli paramagnetic pair breaking can both contribute to the upper critical field of a spin-singlet superconductor. For weak-coupling pairing with an electronic $g$ factor of 2, the Pauli field is $\mu_0H_\mathrm{p}\simeq1.86T_\mathrm{c}$. Spin-orbit scattering can reduce paramagnetic pair breaking and enhance the Pauli limit. In the strong-scattering limit, the effective paramagnetic field scales approximately as $\mu_0H^\mathrm{so}_\mathrm{p}\simeq1.33\sqrt{\lambda_\mathrm{so}}\mu_0H_\mathrm{p}$, where $\lambda_\mathrm{so}$ is the dimensionless spin-orbit scattering parameter in the Werthamer--Helfand--Hohenberg (WHH) theory \cite{Fischer1978,WHH1966}. Large values, including $\lambda_\mathrm{so}>10$ in several Chevrel phases and $\lambda_\mathrm{so}>6$ in \ce{Mo6Se8}, have been inferred from the WHH analysis of the observed upper critical field \cite{Fischer1978}. Such scattering can make orbital pair breaking the dominant limitation. A reliable determination of $\lambda_\mathrm{so}$ for K$_{1+\delta}$Mo$_6$Se$_8$ requires measurements extending to lower temperatures and higher fields than those available here. Nevertheless, a moderate spin-orbit scattering parameter of $\lambda_{\mathrm{so}}\gtrsim1.5$ could raise the effective Pauli limiting field above the observed upper critical field of $\mu_0H_{\mathrm{c2}}(0)=26.7$ T in K$_{1+\delta}$Mo$_6$Se$_8$. By analogy with other Chevrel-phase superconductors, suppressed paramagnetic pair breaking is a plausible scenario and the upper critical field is likely limited by the orbital effect in K$_{1+\delta}$Mo$_6$Se$_8$.

Many Chevrel-phase superconductors are in the dirty limit, where the mean free path $\ell$ is much shorter than the clean-limit coherence length $\xi_0$ \cite{Fischer_1974,Hampshire2022,PENA201595}. The large normal-state residual resistivity of K$_{1+\delta}$Mo$_6$Se$_8$, $\rho_0=[1/\rho_\mathrm{sat}+1/\rho^0_{\mathrm{BG}}]^{-1}=1.99$ m$\Omega$ cm, is consistent with strong scattering. A Drude estimate assuming a spherical Fermi surface gives $\ell\approx0.15$ nm from the experimental DOS and residual resistivity. Because the resistivity is measured on a compacted polycrystalline sample, grain boundaries and porosity can inflate its value and lead to an underestimate of the intragrain mean free path \cite{Rowell2003}. For comparison, $\ell\approx0.66$ nm was estimated for polycrystalline \ce{NaMo6Se8}, whose residual resistivity is approximately 0.5 m$\Omega$ cm \cite{Shi2026Na}. In the K compound, the estimated $\ell$ is much smaller than the effective GL coherence length of 3.5 nm, consistent with a dirty-limit description, although the precise intragrain scattering scale remains uncertain. The single-band dirty-limit WHH orbital crtical field is \cite{WHH1966}
\begin{equation}
\mu_0H^\mathrm{orb}_\mathrm{c2}(0)=-0.693T_\mathrm{c}\mu_0\left(\frac{dH_\mathrm{c2}}{dT}\right)_{T_\mathrm{c}}.
\end{equation}
Using $T_\mathrm{c}^{\mathrm{onset}}=8.9$ K and $\mu_0(dH_\mathrm{c2}/dT)_{T_\mathrm{c}}=-3.64$ T K$^{-1}$ gives $\mu_0H^\mathrm{orb}_\mathrm{c2}(0)=22.45$ T, somewhat below the two-band extrapolation of 26.7 T [Fig.~\ref{fig2}(c)]. This difference may reflect multiband effects, consistent with the slight upward curvature of $\mu_0H_\mathrm{c2}(T)$ near $T_\mathrm{c}$.

In a multiband superconductor, different electronic diffusivities can enhance the orbital upper critical field beyond the single-band WHH prediction, as described by Gurevich's dirty two-band model [Eq.~(\ref{eq:twoband})] \cite{Gurevich2003,GUREVICH2007160}. In the K$_{1.33}$Mo$_6$Se$_8$ calculation, two bands together account for 72.9\% of the DOS at $E_{\mathrm F}$. Their narrow dispersions give low root-mean-square Fermi velocities, $v^\mathrm{rms}_{\mathrm{F},1}=6.12\times10^4$ and $v^\mathrm{rms}_{\mathrm{F},2}=8.91\times10^4$ m s$^{-1}$. Here $v^\mathrm{rms}_{\mathrm{F},i}=\sqrt{\langle v_{\mathrm{F},i}^{2}\rangle_{\mathrm{FS}}}$ ($i=1,2$) denotes the DOS-weighted root-mean-square velocity on the corresponding Fermi-surface sheet. Within a three-dimensional isotropic approximation, and assuming a momentum-independent scattering time within each band, the diffusivity is \cite{Gurevich2003}
\begin{equation}
D_i\simeq\frac{\langle v_{\mathrm{F},i}^{2}\rangle_{\mathrm{FS}}\tau_i}{3}.
\label{eq:band_diffusivity}
\end{equation}
Assuming equal scattering times in the two bands, the calculated velocities give $\eta=D_2/D_1=2.12$. This is of the same order as, but smaller than, the fitted value of 3.68. Unequal band scattering times or the approximate mapping of a multisheet Fermi surface onto a two-band model can account for such a difference \cite{Gozzelino2009}. Although the present polycrystalline measurements do not directly resolve multiple superconducting gaps, the combined results suggest that multiband effects may contribute to the enhancement above the single-band orbital upper critical field.

Even the single-band orbital estimation, $\mu_0H^\mathrm{orb}_\mathrm{c2}(0)=22.45$ T, is large relative to the modest $T_\mathrm{c}$. A short mean free path and low Fermi velocities provide a natural explanation. In the dirty limit, the effective coherence length scales as $\xi\propto(\xi_0\ell)^{1/2}$ and is reduced relative to its clean-limit value $\xi_0$. Consequently, the orbital upper critical field increases as $\mu_0H^\mathrm{orb}_\mathrm{c2}(0)\propto1/\xi^2\propto1/(\xi_0\ell)\propto T_\mathrm{c}/(\ell v_\mathrm{F})$ \cite{Fischer1978}.

Taken together, the results support a picture in which a short mean free path and low Fermi velocities produce a large orbital upper critical field, with a possible additional enhancement from multiband effects. Spin-orbit scattering may reduce the paramagnetic limitation, as proposed for other Chevrel-phase superconductors, but its magnitude remains to be established in K$_{1+\delta}$Mo$_6$Se$_8$. Further high-field measurements and spectroscopic studies on single crystals would help clarify the pair-breaking mechanisms and gap structure.

\section{Conclusions}

We have studied superconductivity in polycrystalline K$_{1+\delta}$Mo$_6$Se$_8$ ($\delta\simeq0.37$), which exhibits an onset transition at $T_\mathrm{c}^{\mathrm{onset}}=8.9$ K and reaches zero resistance at $T_\mathrm{c}^{\mathrm{zero}}=8.4$ K. A large diamagnetic shielding response and a clear specific-heat anomaly establish bulk superconductivity. Point-contact spectroscopy and calorimetry reveal a dominant gap of approximately 1.5--1.7 meV, with a gap ratio above the weak-coupling BCS value. The extrapolated upper critical field, $\mu_0H_\mathrm{c2}(0)=26.7$ T, substantially exceeds the weak-coupling Pauli limiting field. Low Fermi velocities associated with narrow bands, strong electronic scattering, and possible multiband effects provide a basis for a large orbital critical field, while spin-orbit scattering may reduce paramagnetic pair breaking. These findings identify alkali-intercalated selenide Chevrel phases as promising systems for exploring high-field superconductivity.

\section{Acknowledgments}

We thank Yan Liu and Guiwen Wang at the Analytical and Testing Center of Chongqing University for their technical support.  This work was supported by the National Natural Science Foundation of China (Grant Nos. 12474141 and 12304169, 12674193), the Fundamental Research Funds for the Central Universities, China (Grant No. 2025CDJ-IAISYB-034), the Natural Science Foundation of Chongqing, China (Grant No. CSTB2025NSCQ-GPX0729), the Venture and Innovation Support Program for Chongqing Overseas Returnees (Grant No. cx2024007), and the Chinesisch-Deutsches Zentrum für Wissenschaftsförderung through the Chinesisch-Deutsche Mobilitätsprogramm (Grant No. M-0496). Y.C. acknowledges support from the National Natural Science Foundation of China (Grant Nos. 12374081 and 12227806), the Open Research Fund of the Pulsed High Magnetic Field Facility (Grant No. WHMFC2024007), and Huazhong University of Science and Technology. F. H. acknowledges funding through the Deutsche Forschungsgemeinschaft (DFG, German Research Foundation) through Grant No. TRR288—422213477, Project No. A02.

\end{document}